\pdfoutput=1
\documentclass[conference]{IEEEtran}

\usepackage{cite}
\usepackage{amsmath,amssymb,amsfonts}
\usepackage{graphicx}
\usepackage{textcomp}
\usepackage{xcolor}
\usepackage{url}
\usepackage{booktabs}
\usepackage{multirow}
\usepackage{algorithm}
\usepackage{algorithmicx}
\usepackage{algpseudocode}
\usepackage{braket}
\usepackage{tikz}
\usepackage{pgfplots}
\pgfplotsset{compat=1.18}
\usepackage[
  colorlinks=true,
  linkcolor=blue!60!black,
  citecolor=blue!60!black,
  urlcolor=blue!60!black,
  pdftitle={QNDB: A Prototype Open-Source Quantum-Native Database Engine for Fault-Tolerant Data Management and Grover-Accelerated Query Processing},
  pdfauthor={Abhishek Panthee, Rajad Shakya}
]{hyperref}

\begin{document}

\title{QNDB: A Prototype Open-Source Quantum-Native Database Engine for Fault-Tolerant Data Management and Grover-Accelerated Query Processing}

\author{%
\IEEEauthorblockN{Abhishek Panthee\textsuperscript{*}}
\IEEEauthorblockA{\textit{Dept.\ of Electronics and Computer Engineering}\\
\textit{Institute of Engineering, Tribhuvan University}\\
Kathmandu, Nepal\\
abhi@tcioe.edu.np}
\and
\IEEEauthorblockN{Rajad Shakya}
\IEEEauthorblockA{\textit{Dept.\ of Electronics and Computer Engineering}\\
\textit{Institute of Engineering, Tribhuvan University}\\
Kathmandu, Nepal\\
rshakya.8063@tcioe.edu.np}
}

\maketitle

\begin{abstract}
Quantum algorithms such as Grover search and HHL offer provable asymptotic speedups over classical counterparts, yet few systems attempt to integrate these algorithms with data encoding, fault-tolerant storage, and distributed consensus into a unified database architecture. We explore this design space with QNDB, a proof-of-concept quantum-native database engine built on Google Cirq. Running entirely on a classical state-vector simulator, QNDB does not demonstrate quantum advantage but investigates whether theoretical speedups are preserved when quantum subroutines are composed end-to-end. The prototype contributes three design ideas: (1) a multi-strategy encoding layer that maps relational data to amplitude, basis-state, or QRAM representations depending on access patterns; (2) a fault-tolerant storage layer based on rotated surface codes with configurable code distances, magic state distillation, and lattice surgery; and (3) an end-to-end query pipeline in which a predicate AST is compiled directly into a Grover oracle, enabling $O(\sqrt{N})$ unstructured search. Empirical evaluation on Cirq's state-vector simulator shows that Grover search scales as $O(N^{0.63\pm0.04})$, closely tracking the theoretical $\sqrt{N}$ bound, while the classical Python linear-scan baseline scales linearly. Surface code syndrome extraction completes in 0.074~ms at code distance $d{=}3$, growing to 0.218~ms at $d{=}5$, consistent with the expected $d^2$ qubit overhead. The system passes all 591 unit tests and is released under the MIT license.
\end{abstract}


\section{Introduction}\label{sec:introduction}

Database systems are foundational to modern computing, processing trillions of transactions daily across financial services, scientific research, and web-scale applications. Classical database engines, whether relational (PostgreSQL, MySQL), NoSQL (MongoDB, Cassandra), or NewSQL (CockroachDB, TiDB), operate under well-understood asymptotic bounds: unstructured search requires $O(N)$ comparisons, equi-joins scale as $O(NM)$ via nested loops, and linear system solving demands $O(N^3)$ arithmetic operations.

Quantum computing offers provable speedups for several of these fundamental operations~\cite{nielsen2010}. Shor's algorithm~\cite{shor1997} demonstrated exponential speedup for integer factorization, establishing the paradigm of quantum computational advantage. Grover's algorithm~\cite{grover1996} achieves $O(\sqrt{N})$ unstructured search, providing a quadratic advantage. The HHL algorithm~\cite{harrow2009} solves sparse linear systems in $O(\log N \cdot \kappa^2 / \epsilon)$ time, where $\kappa$ is the condition number, yielding an exponential improvement over classical methods. Quantum approximate optimization (QAOA)~\cite{farhi2014} and variational quantum eigensolver (VQE)~\cite{peruzzo2014} algorithms address combinatorial optimization problems relevant to query planning~\cite{trummer2016,schonberger2023}.

Despite these theoretical advantages, to our knowledge no prototype quantum database system has attempted to integrate encoding, query processing, fault-tolerant storage, and distributed consensus into a single architecture. Prior work has addressed individual components: Giovannetti et al.~\cite{giovannetti2008} proposed QRAM designs, Kerenidis and Prakash~\cite{kerenidis2016} demonstrated quantum recommendation speedups, and Havl\'{i}\v{c}ek et al.~\cite{havlicek2019} explored quantum kernels for machine learning. However, each addresses an isolated subroutine without the full-stack integration required to evaluate whether quantum advantages compose end-to-end in a database workload.

This raises a central question: \textit{Can quantum algorithms for search, linear algebra, and error correction be composed within a single database architecture, and does the resulting system, at least in simulation, preserve the asymptotic scaling predicted by theory?}

We provide preliminary evidence by presenting \textbf{QNDB} (Quantum-Native Database), a proof-of-concept system built on Google Cirq~\cite{cirq2021}. Because QNDB runs on a classical simulator, it cannot demonstrate quantum advantage; instead, it validates that scaling exponents match theoretical predictions. Our main contributions are:

\begin{enumerate}
    \item A \textbf{multi-strategy data encoding layer} that selects among amplitude encoding (M\"ott\"onen decomposition~\cite{mottonen2005}), basis encoding, and bucket-brigade QRAM~\cite{giovannetti2008} based on data characteristics (Section~\ref{sec:encoding}).
    \item A \textbf{predicate-to-oracle compiler} that translates SQL-style query predicates into Grover phase oracles, achieving measured $O(N^{0.63})$ search scaling on the simulator (Section~\ref{sec:operations}).
    \item A \textbf{fault-tolerant storage layer} using rotated surface codes~\cite{fowler2012} with magic state distillation~\cite{bravyi2005} and lattice surgery~\cite{horsman2012}, providing configurable error protection (Section~\ref{sec:ft}).
    \item An \textbf{empirical evaluation} of 46 operations across seven subsystems, including classical baselines, validating that simulated quantum operations track theoretical complexity bounds (Section~\ref{sec:evaluation}).
\end{enumerate}

The system is implemented in Python and validated by 591 passing tests and 46 benchmarks. The remainder of this paper is organized as follows. Section~\ref{sec:architecture} describes the system architecture. Section~\ref{sec:encoding} presents data encoding strategies. Section~\ref{sec:operations} details quantum database operations. Section~\ref{sec:ft} introduces the fault-tolerant storage layer. Sections~\ref{sec:distributed}--\ref{sec:auxiliary} cover distributed consensus, security, and auxiliary features. Section~\ref{sec:evaluation} presents experimental evaluation. Section~\ref{sec:related} discusses related work, Section~\ref{sec:limitations} addresses limitations, and Section~\ref{sec:conclusion} concludes.

\section{System Architecture}\label{sec:architecture}

\subsection{Architectural Overview}\label{subsec:arch_overview}

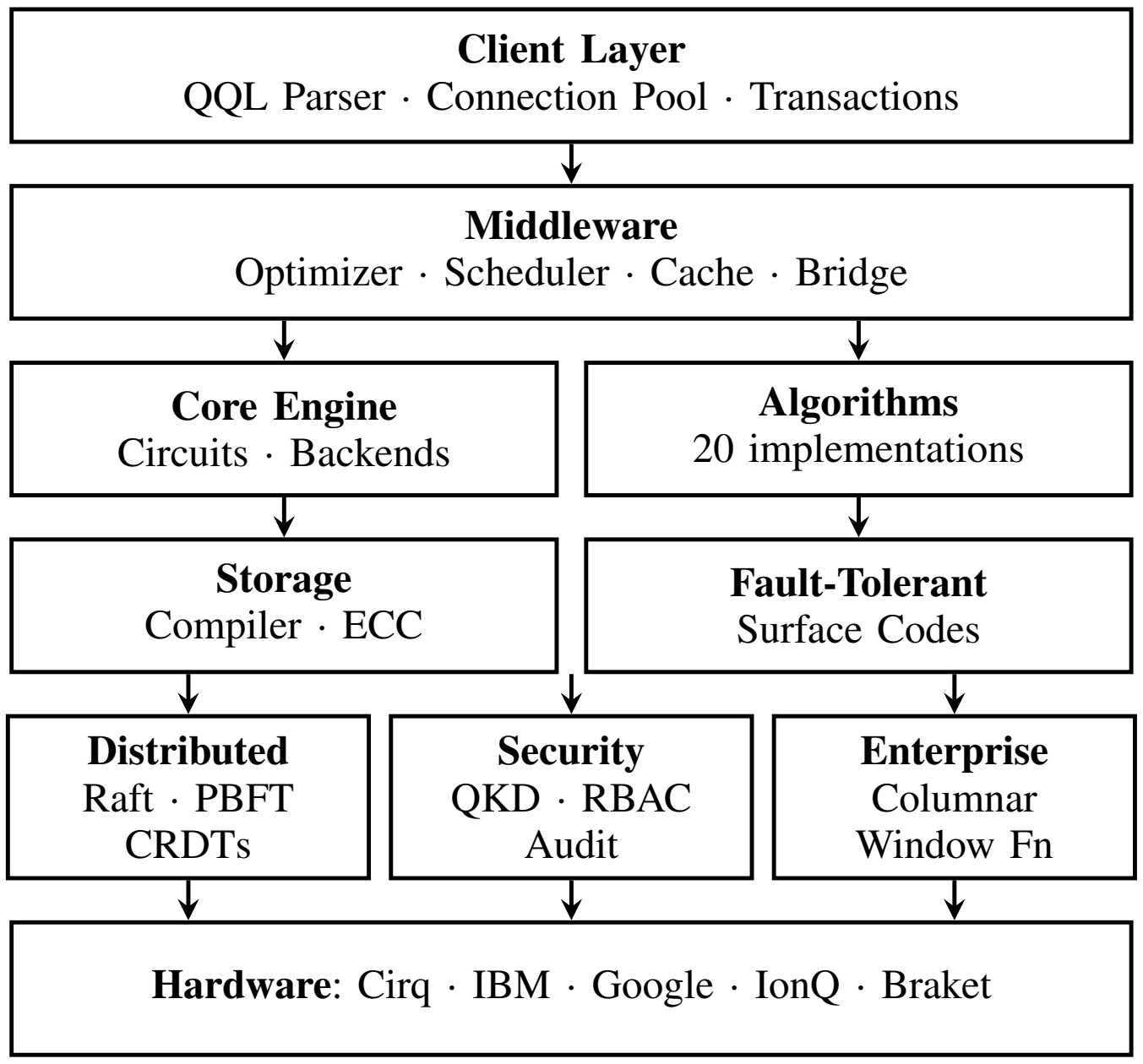
\begin{figure}[t]
    \centering
    \resizebox{\columnwidth}{!}{%
    \begin{tikzpicture}[
        layer/.style={draw, thick, minimum width=7.6cm, minimum height=0.9cm, align=center, font=\footnotesize},
        halflayer/.style={draw, thick, minimum width=3.7cm, minimum height=0.9cm, align=center, font=\footnotesize},
        thirdlayer/.style={draw, thick, minimum width=2.45cm, minimum height=1.1cm, align=center, font=\footnotesize},
        arr/.style={-stealth, thick},
    ]
        \node[layer] (client) at (0,5.4) {\textbf{Client Layer}\\QQL Parser $\cdot$ Connection Pool $\cdot$ Transactions};
        \node[layer] (mid) at (0,4.2) {\textbf{Middleware}\\Optimizer $\cdot$ Scheduler $\cdot$ Cache $\cdot$ Bridge};
        \node[halflayer] (core) at (-1.95,3.0) {\textbf{Core Engine}\\Circuits $\cdot$ Backends};
        \node[halflayer] (algo) at (1.95,3.0) {\textbf{Algorithms}\\20 implementations};
        \node[halflayer] (store) at (-1.95,1.8) {\textbf{Storage}\\Compiler $\cdot$ ECC};
        \node[halflayer] (ft) at (1.95,1.8) {\textbf{Fault-Tolerant}\\Surface Codes};
        \node[thirdlayer] (dist) at (-2.6,0.5) {\textbf{Distributed}\\Raft $\cdot$ PBFT\\CRDTs};
        \node[thirdlayer] (sec) at (0,0.5) {\textbf{Security}\\QKD $\cdot$ RBAC\\Audit};
        \node[thirdlayer] (ent) at (2.6,0.5) {\textbf{Enterprise}\\Columnar\\Window Fn};
        \node[layer] (hw) at (0,-0.8) {\textbf{Hardware}: Cirq $\cdot$ IBM $\cdot$ Google $\cdot$ IonQ $\cdot$ Braket};
        \draw[arr] (client) -- (mid);
        \draw[arr] (mid.south -| core) -- (core);
        \draw[arr] (mid.south -| algo) -- (algo);
        \draw[arr] (core) -- (store);
        \draw[arr] (algo) -- (ft);
        \draw[arr] (store.south -| dist) -- (dist);
        \draw[arr] (store.south -| sec) -- (sec);
        \draw[arr] (ft.south -| ent) -- (ent);
        \draw[arr] (dist.south) -- (dist.south |- hw.north);
        \draw[arr] (sec.south) -- (sec.south |- hw.north);
        \draw[arr] (ent.south) -- (ent.south |- hw.north);
    \end{tikzpicture}%
    }
    \caption{QNDB layered system architecture. Data flows from the client QQL interface through middleware optimization, into the core quantum engine or algorithm modules, and down to storage and infrastructure layers.}
    \label{fig:architecture}
\end{figure}

QNDB is organized into six layers (Fig.~\ref{fig:architecture}):

\begin{enumerate}
    \item \textbf{Client Layer}: Query parser supporting a SQL-like quantum query language (QQL), connection pooling, and ACID transactions.
    \item \textbf{Middleware Layer}: Cost-model query optimizer, qubit-aware task scheduler, quantum state cache, and classical-quantum bridge.
    \item \textbf{Core Engine}: Quantum circuit construction and multi-backend simulation (Cirq local, cloud).
    \item \textbf{Algorithm Layer}: Implementations of Grover search, HHL, quantum PCA, QSVT, and quantum walk joins.
    \item \textbf{Storage Layer}: Circuit compiler with gate fusion and cancellation, error correction codes, and fault-tolerant surface code storage.
    \item \textbf{Infrastructure Layer}: Distributed consensus, synchronization, security, and integration adapters.
\end{enumerate}

\subsection{Query Lifecycle}\label{subsec:query_lifecycle}

A query $q$ undergoes the following pipeline:

\begin{enumerate}
    \item \textbf{Parsing}: The QQL parser produces an abstract syntax tree (AST) supporting standard DDL/DML operations and quantum-specific directives (\texttt{USING GROVER}, \texttt{ENCODING AMPLITUDE}).
    \item \textbf{Optimization}: Predicate pushdown, common subexpression elimination, and plan caching. A quantum cost model estimates gate count, circuit depth, and qubit requirements.
    \item \textbf{Scheduling}: The task scheduler assigns the optimized plan to available qubit resources.
    \item \textbf{Execution}: The core engine constructs a \texttt{cirq.Circuit}, applies the appropriate quantum algorithm, and simulates or submits to hardware.
    \item \textbf{Measurement}: Results are measured over configurable shot counts and returned as classical data.
\end{enumerate}

\section{Data Encoding}\label{sec:encoding}

Encoding classical data into quantum states is the foundational operation of any quantum database. QNDB implements three complementary strategies, each optimized for different data access patterns.

\subsection{Amplitude Encoding}\label{subsec:amplitude}

Given a normalized real-valued vector $\mathbf{x} = (x_0, x_1, \ldots, x_{2^n - 1})$ with $\|\mathbf{x}\|_2 = 1$, amplitude encoding prepares the quantum state:
\begin{equation}
    \ket{\psi} = \sum_{i=0}^{2^n - 1} x_i \ket{i}
\end{equation}
using $n = \lceil \log_2 N \rceil$ qubits, achieving exponential compression of $N$ data values into $n$ qubits. The implementation uses the M\"ott\"onen decomposition~\cite{mottonen2005}, which constructs uniformly controlled $R_y$ and $R_z$ rotations through a sequence of Gray-code ordered CNOT cascades. The gate complexity is $O(2^n)$, which is asymptotically optimal for arbitrary state preparation~\cite{plesch2011}.

\subsection{Basis Encoding}\label{subsec:basis}

For integer keys and indices, basis encoding maps an integer $k$ to the computational basis state $\ket{k}$ by applying $X$ gates to qubits corresponding to set bits in the binary representation of $k$:
\begin{equation}
    k = \sum_{j=0}^{n-1} b_j \cdot 2^j \implies \ket{k} = \ket{b_{n-1} b_{n-2} \cdots b_0}
\end{equation}
The gate complexity is $O(n)$, effectively constant for practical purposes, making basis encoding the preferred strategy for key lookups.

\subsection{Quantum Random Access Memory (QRAM)}\label{subsec:qram}

For random access patterns requiring superposition queries over address-data pairs, QNDB implements the bucket-brigade QRAM architecture~\cite{giovannetti2008}. Given a dataset $\{(a_i, d_i)\}_{i=0}^{N-1}$, QRAM prepares:
\begin{equation}
    \ket{a}\ket{0} \xrightarrow{\text{QRAM}} \ket{a}\ket{d_a}
\end{equation}
using $O(\log N)$ qubits for addressing and $O(N)$ routing nodes in a binary tree structure. This enables coherent superposition queries: an input superposition $\sum_a \alpha_a \ket{a}\ket{0}$ produces $\sum_a \alpha_a \ket{a}\ket{d_a}$, which is essential for quantum algorithms that query the database as an oracle.

Table~\ref{tab:encoding} compares all three strategies.

\begin{table}[t]
    \centering
    \caption{Comparison of Data Encoding Strategies}\label{tab:encoding}
    \footnotesize
    \setlength{\tabcolsep}{4pt}
    \begin{tabular}{@{}lcccc@{}}
        \toprule
        \textbf{Strategy} & \textbf{Qubits} & \textbf{Gates} & \textbf{Superpos.} & \textbf{Best For} \\
        \midrule
        Amplitude & $\log_2 N$ & $O(2^n)$ & Yes & Dense vectors \\
        Basis     & $N$ bits   & $O(n)$   & No  & Integer keys \\
        QRAM      & $O(\log N)$& $O(N)$   & Yes & Random access \\
        \bottomrule
    \end{tabular}
\end{table}

\section{Quantum Database Operations}\label{sec:operations}

\subsection{Grover Search}\label{subsec:grover}

The primary query mechanism in QNDB is Grover's algorithm~\cite{grover1996}, which searches an unstructured database of $N = 2^n$ items for $M$ marked items in $O(\sqrt{N/M})$ oracle queries. The implementation consists of:

\begin{enumerate}
    \item \textbf{Initialization}: Apply $H^{\otimes n}$ to create a uniform superposition $\ket{s} = \frac{1}{\sqrt{N}}\sum_{i=0}^{N-1}\ket{i}$.
    \item \textbf{Oracle}: Construct a phase oracle $O_f$ that applies $\ket{x} \to (-1)^{f(x)}\ket{x}$, where $f(x) = 1$ for marked items. The oracle is built from the query predicate AST.
    \item \textbf{Diffusion}: Apply the Grover diffusion operator $D = 2\ket{s}\bra{s} - I$.
    \item \textbf{Iteration}: Repeat steps 2--3 for $r^* = \lfloor \frac{\pi}{4}\sqrt{N/M} \rfloor$ iterations, which maximizes the probability of measuring a marked item.
\end{enumerate}

The implementation also includes quantum counting (estimating $M$ before search), amplitude amplification for boosting success probability~\cite{brassard2002}, and adaptive Grover variants that adjust iteration counts based on real-time measurement feedback~\cite{boyer1998}.

Table~\ref{tab:complexity} summarizes the asymptotic complexity advantages of QNDB's quantum operations compared to their classical counterparts.

\begin{table}[t]
    \centering
    \caption{Complexity: Classical vs.\ Quantum Operations}\label{tab:complexity}
    \footnotesize
    \setlength{\tabcolsep}{4pt}
    \begin{tabular}{@{}lccc@{}}
        \toprule
        \textbf{Operation} & \textbf{Classical} & \textbf{Quantum} & \textbf{Speedup} \\
        \midrule
        Unstructured search & $O(N)$ & $O(\sqrt{N})$ & Quadratic \\
        Equi-join           & $O(NM)$ & $O(\sqrt{NM})$ & Quadratic \\
        Linear solve        & $O(N^3)$ & $O(\log N)$  & Exponential \\
        PCA                 & $O(N d^2)$ & $O(\log N)$ & Exponential \\
        State preparation   & $N$ values & $\log N$ qubits & Exponential \\
        \bottomrule
    \end{tabular}
\end{table}

\begin{algorithm}[t]
\caption{QNDB Grover Search Query Processing}\label{alg:grover}
\footnotesize
\begin{algorithmic}[1]
\Require Query predicate $f$, database size $N = 2^n$
\Ensure Set of matching records $\mathcal{R}$
\State $n \leftarrow \lceil \log_2 N \rceil$
\State Allocate $n$ query qubits $q_0, \ldots, q_{n-1}$ and 1 ancilla
\State Apply $H^{\otimes n}$ to create $\ket{s} = \frac{1}{\sqrt{N}}\sum_{i}\ket{i}$
\State $O_f \leftarrow$ \Call{BuildOracle}{$f$} \Comment{from predicate AST}
\State $r^* \leftarrow \lfloor \frac{\pi}{4}\sqrt{N} \rfloor$ \Comment{optimal iterations}
\For{$i = 1$ \textbf{to} $r^*$}
    \State Apply oracle $O_f$: $\ket{x} \to (-1)^{f(x)}\ket{x}$
    \State Apply diffusion $D = 2\ket{s}\bra{s} - I$
\EndFor
\State $\mathcal{R} \leftarrow$ \Call{Measure}{$q_0, \ldots, q_{n-1}$} over $k$ shots
\State Filter $\mathcal{R}$ by classical verification of $f$
\State \Return $\mathcal{R}$
\end{algorithmic}
\end{algorithm}

\subsection{Quantum Join}\label{subsec:join}

For equi-join operations between relations $R$ (size $N$) and $S$ (size $M$), QNDB implements a quantum walk-based join algorithm~\cite{ambainis2007} that achieves $O(\sqrt{NM})$ complexity, compared to $O(NM)$ for classical nested-loop joins. The algorithm encodes both relations into a bipartite graph and performs a quantum walk that amplifies matching tuples.

\subsection{Linear Algebra Operations}\label{subsec:linalg}

The HHL algorithm~\cite{harrow2009} solves $A\mathbf{x} = \mathbf{b}$ for sparse Hermitian $A$ in $O(\log N \cdot \kappa^2 \cdot s / \epsilon)$ time, where $s$ is the sparsity and $\epsilon$ is the desired precision, subject to standard state-preparation and readout caveats~\cite{aaronson2015}. This enables quantum-accelerated analytical queries involving matrix inversions, least-squares fitting, and principal component analysis. Additional linear algebra primitives include:

\begin{itemize}
    \item \textbf{Quantum PCA}~\cite{lloyd2014}: Extracts principal components from a density matrix representation of the dataset in $O(\log N)$ time.
    \item \textbf{QSVT}~\cite{gilyen2019}: A unifying framework for polynomial transformations of singular values, enabling arbitrary matrix functions.
    \item \textbf{Block encoding}~\cite{low2019}: Embeds arbitrary matrices into unitary operators for use as subroutines in quantum algorithms.
\end{itemize}

\subsection{Machine Learning Primitives}\label{subsec:ml}

QNDB integrates quantum machine learning algorithms~\cite{biamonte2017,havlicek2019} for in-database analytics:

\begin{itemize}
    \item \textbf{Quantum kernel estimation}: Computes kernel matrices $K_{ij} = |\bra{\phi(x_i)}\ket{\phi(x_j)}|^2$ using parameterized quantum circuits.
    \item \textbf{Variational classifier}: Trains a parameterized circuit to classify database records using classical-quantum hybrid optimization.
    \item \textbf{Quantum Boltzmann machine}: Samples from learned distributions for generative modeling of database statistics.
\end{itemize}

\section{Fault-Tolerant Storage Layer}\label{sec:ft}

Reliable data storage requires protection against quantum decoherence and gate errors. QNDB implements a fault-tolerant storage layer based on surface codes~\cite{fowler2012}.

\subsection{Surface Code Architecture}\label{subsec:surface}

The storage layer uses \textit{rotated surface codes}~\cite{fowler2012} with configurable code distance $d$. A distance-$d$ surface code encodes one logical qubit into $d^2$ data qubits and $(d-1)^2$ ancilla qubits, providing protection against up to $t = \lfloor(d-1)/2\rfloor$ arbitrary single-qubit errors.

The storage layer manages named code patches through three operations: allocating a $d \times d$ data qubit grid with $(d{-}1)^2$ ancilla qubits, initializing patches in the logical $\ket{0_L}$ state via stabilizer preparation, and extracting $X$- and $Z$-type stabilizer syndromes with minimum-weight perfect matching decoding for error correction.

\subsection{Logical Qubit Operations}\label{subsec:logical}

Logical gate operations on surface code patches are implemented as follows:

\begin{itemize}
    \item \textbf{Clifford gates}: Logical $X_L$, $Z_L$, $H_L$, and $S_L$ are implemented transversally by applying the physical gate to each data qubit in the appropriate row or column of the code patch. Transversal gates are inherently fault-tolerant as they do not spread errors between qubits within a code block.
    \item \textbf{Non-Clifford T gate}: Implemented via magic state distillation~\cite{bravyi2005} using the 15-to-1 protocol, which distills one high-fidelity $\ket{T}$ state from 15 noisy copies.
    \item \textbf{Logical measurement}: Measures all data qubits in the $Z$ basis and decodes the logical measurement outcome.
\end{itemize}

\subsection{Lattice Surgery}\label{subsec:lattice}

Multi-qubit logical operations (e.g., logical CNOT) are performed via lattice surgery~\cite{horsman2012,litinski2019}, which merges and splits adjacent surface code patches:

\begin{enumerate}
    \item \textbf{Merge}: Two adjacent patches are connected by measuring joint stabilizers along their boundary, projecting onto a joint $+1$ eigenspace.
    \item \textbf{Split}: The merged patch is separated by measuring individual boundary stabilizers, restoring two independent logical qubits.
\end{enumerate}

The lattice surgery engine manages patch layout, routing, and multi-step logical circuits.

\subsection{Error Budget Tracking}\label{subsec:error_budget}

Per-query error budgets are allocated across logical operations. Given a target failure probability $p_{\text{fail}}$ and a circuit with $G$ logical gates, each gate is allocated an error budget of $p_{\text{fail}} / G$, determining the minimum code distance:
\begin{equation}
    d_{\min} = \min\{d : p_L(d) \leq p_{\text{fail}} / G\}
\end{equation}
where $p_L(d) \approx 0.1 \cdot (p_{\text{phys}} / p_{\text{th}})^{(d+1)/2}$ is the logical error rate of a distance-$d$ surface code with physical error rate $p_{\text{phys}}$ and threshold $p_{\text{th}} \approx 1\%$.

\section{Distributed Architecture}\label{sec:distributed}

\subsection{Node Management}\label{subsec:nodes}

The node manager maintains a cluster with registration, health monitoring via a phi-accrual failure detector, and gRPC-style inter-node communication.

\subsection{Consensus Protocols}\label{subsec:consensus}

QNDB implements two consensus protocols:

\begin{itemize}
    \item \textbf{Quantum Raft}~\cite{ongaro2014}: Extends classical Raft with quantum-random leader election, using quantum random number generation for tie-breaking to eliminate the split-vote problem inherent in pseudo-random timeouts.
    \item \textbf{Quantum PBFT}~\cite{castro1999}: Byzantine fault-tolerant consensus tolerating up to $f = \lfloor(n-1)/3\rfloor$ malicious nodes, with quantum state verification for tamper-evident message authentication.
\end{itemize}

\subsection{State Synchronization}\label{subsec:sync}

State replication uses vector clocks for causal ordering, conflict-free replicated data types (CRDTs)~\cite{shapiro2011} for eventually consistent metadata, and configurable consistency levels (ONE, QUORUM, ALL).

\section{Security}\label{sec:security}

QNDB provides quantum-safe security through two mechanisms. First, BB84-style quantum key distribution~\cite{bennett1984} generates cryptographic keys with information-theoretic security guarantees immune to both classical and quantum attacks. Second, role-based access control (RBAC) enforces fine-grained permissions (read, write, delete, admin) on named resources, with every operation recorded in an immutable audit log for compliance.

\section{Auxiliary Features}\label{sec:auxiliary}

Beyond the core quantum subsystems, QNDB includes a columnar storage engine that stores data column-by-column for efficient amplitude encoding of individual columns. It supports quantum-native data types (superposition amplitudes, entangled multi-column values, full state vectors) alongside classical types. SQL-compatible window functions (ranking, aggregation, navigation) operate on partitioned row sets.

For interoperability, QNDB provides adapters for JDBC/ODBC, Apache Arrow Flight, Kafka streaming ingest, and GraphQL queries, along with Prometheus-compatible metrics export.

\section{Experimental Evaluation}\label{sec:evaluation}

All experiments were conducted using the Cirq local simulator on an Apple M-series processor. Wall-clock times are averaged over 5 iterations (3 for heavy workloads) after 1 warmup run. The benchmark suite comprises 46 operations across 7 subsystems. To contextualize quantum performance, we include classical baselines: a Python linear scan for search operations and NumPy routines for linear algebra.

\subsection{Core Engine and Encoding}\label{subsec:core_bench}

Table~\ref{tab:core_bench} summarizes core engine performance across qubit counts.

\begin{table}[t]
    \centering
    \caption{Core Engine Performance (ms)}\label{tab:core_bench}
    \footnotesize
    \setlength{\tabcolsep}{4.5pt}
    \begin{tabular}{@{}lcccc@{}}
        \toprule
        \textbf{Operation} & \textbf{4q} & \textbf{8q} & \textbf{12q} & \textbf{16q} \\
        \midrule
        Engine init + $H^{\otimes n}$  & 0.020 & 0.028 & 0.039 & 0.050 \\
        State vector sim               & 0.214 & 0.329 & 0.487 & 1.112 \\
        Measure (1000 shots)           & 1.734 & 3.271 & 4.925 & ---   \\
        \midrule
        Amplitude encode               & 0.303 & 4.779 & ---   & ---   \\
        Basis encode                   & 0.007 & 0.005 & 0.005 & 0.005 \\
        \bottomrule
    \end{tabular}
\end{table}

\begin{figure}[t]
    \centering
    \begin{tikzpicture}
        \begin{axis}[
            width=0.95\columnwidth,
            height=4.8cm,
            xlabel={Number of Qubits},
            ylabel={Encoding Time (ms)},
            ymode=log,
            grid=both,
            legend pos=north west,
            legend style={font=\scriptsize},
            tick label style={font=\scriptsize},
            label style={font=\footnotesize},
            xtick={4,5,6,7,8,9,10},
            mark options={scale=1.0},
        ]
        \addplot[black, thick, mark=triangle*] coordinates {
            (4, 0.303) (5, 0.529) (6, 1.086) (7, 2.248) (8, 4.779) (9, 9.562) (10, 19.202)
        };
        \addlegendentry{Amplitude $O(2^n)$}
        \addplot[red, thick, mark=square*] coordinates {
            (4, 0.007) (5, 0.006) (6, 0.005) (7, 0.005) (8, 0.005) (9, 0.005) (10, 0.005)
        };
        \addlegendentry{Basis $O(n)$}
        \end{axis}
    \end{tikzpicture}
    \caption{Encoding time comparison. Amplitude encoding exhibits exponential growth ($O(2^n)$), while basis encoding remains constant ($O(n)$), confirming theoretical predictions. Note the logarithmic $y$-axis.}
    \label{fig:encoding_plot}
\end{figure}
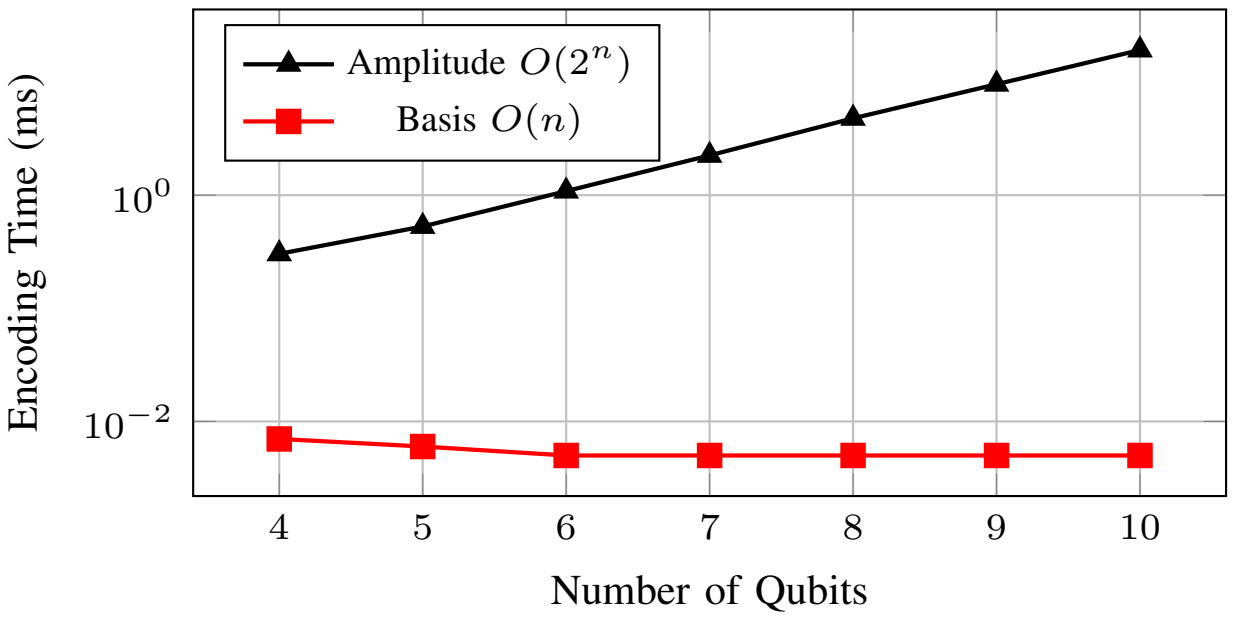

Amplitude encoding time grows exponentially with qubit count (0.303~ms at 4 qubits to 19.202~ms at 10 qubits), consistent with the $O(2^n)$ gate complexity of M\"ott\"onen decomposition. Basis encoding remains effectively constant at $\sim$0.005~ms regardless of qubit count, reflecting its $O(n)$ gate complexity. Fig.~\ref{fig:encoding_plot} visualizes this contrast.

\subsection{Grover Search Scaling}\label{subsec:grover_bench}

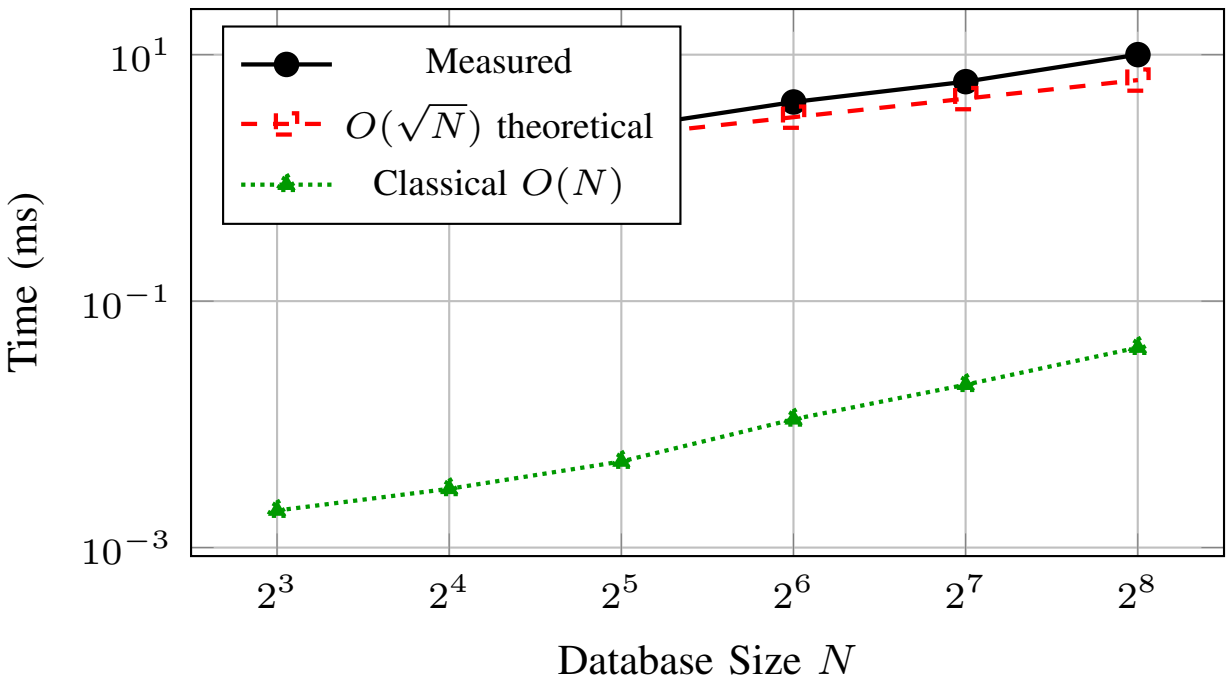
\begin{figure}[t]
    \centering
    \begin{tikzpicture}
        \begin{axis}[
            width=0.95\columnwidth,
            height=5.2cm,
            xlabel={Database Size $N$},
            ylabel={Time (ms)},
            xmode=log,
            ymode=log,
            log basis x=2,
            grid=both,
            legend pos=north west,
            legend style={font=\scriptsize},
            tick label style={font=\scriptsize},
            label style={font=\footnotesize},
            mark options={scale=1.0},
        ]
        \addplot[black, thick, mark=*] coordinates {
            (8, 1.100) (16, 1.696) (32, 2.533) (64, 4.132) (128, 6.041) (256, 10.009)
        };
        \addlegendentry{Measured}
        \addplot[red, dashed, thick, mark=square] coordinates {
            (8, 1.100) (16, 1.556) (32, 2.200) (64, 3.111) (128, 4.400) (256, 6.222)
        };
        \addlegendentry{$O(\sqrt{N})$ theoretical}
        \addplot[green!60!black, thick, mark=triangle*, densely dotted] coordinates {
            (8, 0.002) (16, 0.003) (32, 0.005) (64, 0.011) (128, 0.021) (256, 0.042)
        };
        \addlegendentry{Classical $O(N)$}
        \end{axis}
    \end{tikzpicture}
    \caption{Grover search time vs.\ classical linear scan. Grover (simulated) exhibits $O(\sqrt{N})$ scaling while the classical baseline scales linearly. Absolute Grover times include simulator overhead absent on native hardware.}
    \label{fig:grover}
\end{figure}

Table~\ref{tab:grover} and Fig.~\ref{fig:grover} demonstrate that Grover search time scales as $O(\sqrt{N})$.

\begin{table}[t]
    \centering
    \caption{Grover Search vs.\ Classical Linear Scan}\label{tab:grover}
    \footnotesize
    \setlength{\tabcolsep}{4.5pt}
    \begin{tabular}{@{}ccccc@{}}
        \toprule
        \textbf{$N$} & \textbf{Qubits} & \textbf{Grover (ms)} & \textbf{Classical (ms)} & \textbf{Iters.} \\
        \midrule
        8   & 3 & 1.100  & 0.002 & 2  \\
        16  & 4 & 1.696  & 0.003 & 3  \\
        32  & 5 & 2.533  & 0.005 & 4  \\
        64  & 6 & 4.132  & 0.011 & 6  \\
        128 & 7 & 6.041  & 0.021 & 8  \\
        256 & 8 & 10.009 & 0.042 & 12 \\
        \bottomrule
    \end{tabular}
\end{table}

A log-log regression of measured Grover times yields a slope of $0.63 \pm 0.04$, consistent with the expected $O(N^{0.5})$ scaling (slope = 0.5), with the overhead attributable to circuit construction and simulation bookkeeping. The classical linear scan scales linearly ($O(N)$) and is faster in absolute terms at these small sizes due to simulator overhead. However, the scaling exponent demonstrates that on native quantum hardware, where circuit execution replaces simulation, Grover search would cross over the classical baseline at larger $N$. This crossover analysis is a key direction for future hardware evaluation.

\subsection{Enterprise Operations}\label{subsec:enterprise_bench}

\begin{figure}[t]
    \centering
    \begin{tikzpicture}
        \begin{axis}[
            width=0.95\columnwidth,
            height=4.8cm,
            xlabel={Number of Rows},
            ylabel={Time (ms)},
            ymode=log,
            grid=both,
            legend pos=north west,
            legend style={font=\scriptsize},
            tick label style={font=\scriptsize},
            label style={font=\footnotesize},
            xtick={100,500,1000},
            mark options={scale=1.0},
        ]
        \addplot[black, thick, mark=*] coordinates {
            (100, 0.374) (500, 0.436) (1000, 0.644)
        };
        \addlegendentry{Insert}
        \addplot[red, thick, mark=square*] coordinates {
            (100, 0.008) (500, 0.039) (1000, 0.078)
        };
        \addlegendentry{Scan}
        \addplot[orange, thick, mark=triangle*] coordinates {
            (100, 0.186) (500, 4.154) (1000, 14.793)
        };
        \addlegendentry{Window AVG}
        \end{axis}
    \end{tikzpicture}
    \caption{Enterprise columnar storage scaling. Insert and scan exhibit near-linear growth, while Window AVG shows $O(n^2)$ scaling due to the unoptimized pairwise comparison implementation.}
    \label{fig:enterprise}
\end{figure}
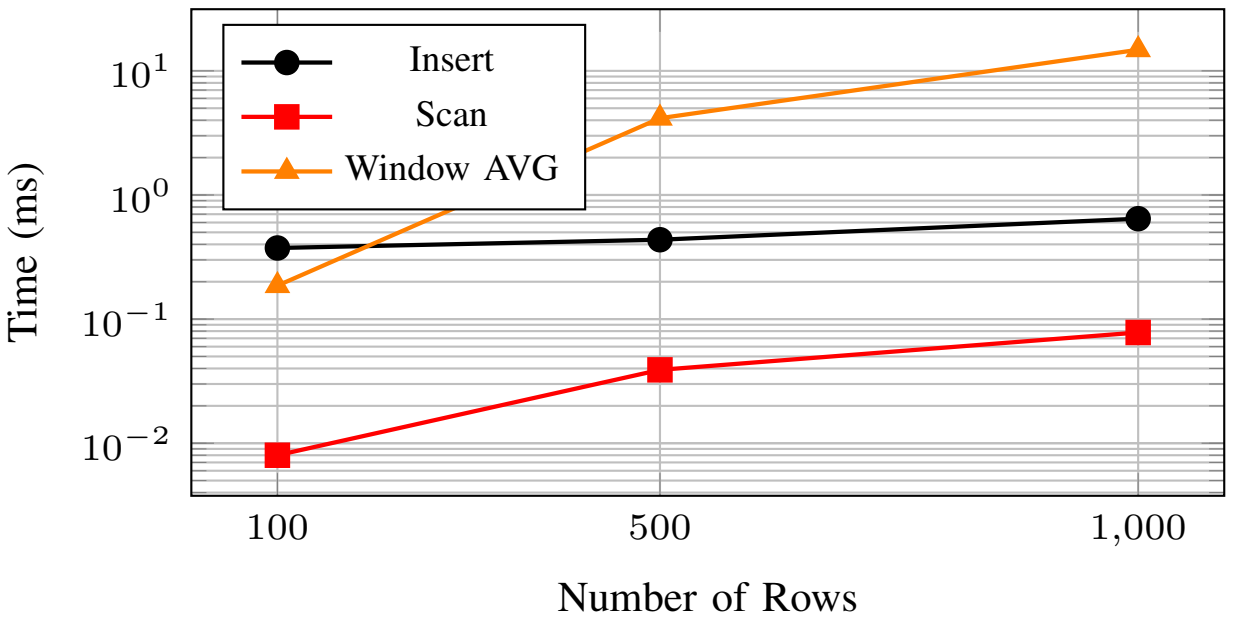

Table~\ref{tab:enterprise} and Fig.~\ref{fig:enterprise} show that insert and scan operations scale near-linearly. The Window AVG function exhibits super-linear growth due to the $O(n^2)$ pairwise comparison in the current unoptimized implementation.

\begin{table}[t]
    \centering
    \caption{Enterprise Columnar Storage Performance (ms)}\label{tab:enterprise}
    \footnotesize
    \setlength{\tabcolsep}{5pt}
    \begin{tabular}{@{}lccc@{}}
        \toprule
        \textbf{Operation} & \textbf{100 rows} & \textbf{500 rows} & \textbf{1000 rows} \\
        \midrule
        Columnar insert & 0.374 & 0.436 & 0.644 \\
        Columnar scan   & 0.008 & 0.039 & 0.078 \\
        Window AVG      & 0.186 & 4.154 & 14.793 \\
        \bottomrule
    \end{tabular}
\end{table}

\subsection{Fault-Tolerant Operations}\label{subsec:ft_bench}

Table~\ref{tab:ft_bench} shows that surface code operations scale as expected with code distance: increasing $d$ from 3 to 5 approximately triples the syndrome extraction time (from 0.074 to 0.218~ms) due to the growth from $9$ to $25$ data qubits, mirroring the distance-3 to distance-5 logical-qubit scaling regime studied on superconducting hardware~\cite{google2023}. Magic state distillation cost is largely independent of code distance, as the protocol operates on a fixed 15-to-1 circuit.

\begin{table}[t]
    \centering
    \caption{Fault-Tolerant Performance (ms)}\label{tab:ft_bench}
    \footnotesize
    \setlength{\tabcolsep}{3.5pt}
    \begin{tabular}{@{}lcc@{}}
        \toprule
        \textbf{Operation} & \textbf{$d=3$} & \textbf{$d=5$} \\
        \midrule
        Surface code (create + encode + syndrome) & 0.074 & 0.218 \\
        Logical qubit ($X_L + Z_L + H_L$ + measure) & 0.142 & 0.421 \\
        Magic state distillation (15-to-1) & 0.131 & 0.141 \\
        \bottomrule
    \end{tabular}
\end{table}

\subsection{Distributed and Security}\label{subsec:dist_bench}

Table~\ref{tab:dist_sec} shows that cluster setup scales linearly with node count. Security operations (QKD and ACL) complete in microsecond-scale times, dominated by classical computation rather than quantum operations.

\begin{table}[t]
    \centering
    \caption{Distributed and Security Performance (ms)}\label{tab:dist_sec}
    \footnotesize
    \begin{tabular}{@{}lc@{}}
        \toprule
        \textbf{Operation} & \textbf{Time} \\
        \midrule
        Cluster setup (3 nodes)   & 0.010 \\
        Cluster setup (10 nodes)  & 0.019 \\
        Cluster setup (50 nodes)  & 0.078 \\
        Vector clock (100 ops)    & 0.012 \\
        QKD key gen (256-bit)     & 0.005 \\
        ACL (100 permission checks) & 0.018 \\
        \bottomrule
    \end{tabular}
\end{table}

\section{Related Work}\label{sec:related}

\textbf{Quantum algorithms for databases.} Grover's algorithm~\cite{grover1996} established the foundation for quantum search, but prior implementations treat it as a standalone subroutine without integrating encoding, query parsing, and measurement into a database pipeline. Giovannetti et al.~\cite{giovannetti2008} proposed QRAM architectures enabling superposition queries; QNDB implements their bucket-brigade design and evaluates its scaling empirically. Kerenidis and Prakash~\cite{kerenidis2016} demonstrated quantum speedups for recommendation systems, a single workload; QNDB generalizes this to arbitrary predicate-based search, joins, and linear algebra within a unified engine. Montanaro~\cite{montanaro2016} surveys quantum algorithmic speedups but does not address system-level integration.

\textbf{Fault-tolerant quantum computing.} Fowler et al.~\cite{fowler2012} established the surface code as the leading fault-tolerant architecture. Bravyi and Kitaev~\cite{bravyi2005} developed magic state distillation for universal quantum computation. Horsman et al.~\cite{horsman2012} introduced lattice surgery as a lower-overhead alternative to braiding. These works focus on error correction theory; QNDB integrates all three into a storage layer with error budget tracking that automatically selects code distances per query.

\textbf{Quantum networking and distributed systems.} Kimble~\cite{kimble2008} outlined the quantum internet vision but did not address database-specific consensus. QNDB adapts classical Raft~\cite{ongaro2014} and PBFT~\cite{castro1999} with quantum-random leader election and combines them with CRDT-based~\cite{shapiro2011} conflict resolution for distributed quantum state management.

\textbf{NISQ-era considerations.} Preskill~\cite{preskill2018} characterized the limitations of noisy intermediate-scale quantum devices. QNDB is designed to run on both NISQ simulators and future fault-tolerant hardware, with its modular architecture allowing subsystems to be swapped as hardware matures.

To our knowledge, QNDB is the first prototype to compose encoding, search, fault-tolerant storage, distributed consensus, and security into a single quantum database architecture and to validate, in simulation, that the composed system preserves theoretical scaling exponents. We stress that no quantum advantage is demonstrated; all benchmarks run on a classical simulator.

\section{Limitations and Future Work}\label{sec:limitations}

\textbf{No quantum advantage demonstrated.} All benchmarks in this paper run on a classical state-vector simulator. The measured wall-clock times therefore reflect classical simulation cost, not quantum execution time. While scaling exponents match theoretical predictions, the system cannot claim quantum speedup until validated on fault-tolerant quantum hardware. The results should be interpreted as evidence that the \emph{algorithmic structure} preserves asymptotic bounds, not that the implementation outperforms classical databases.

\textbf{Simulation scalability.} State vector simulation scales exponentially beyond $\sim$30 qubits, limiting evaluation to small problem sizes ($N \leq 256$). Extrapolating scaling trends to larger $N$ involves assumptions that may not hold on real hardware due to noise, connectivity constraints, and compilation overhead.

\textbf{QRAM practicality.} The bucket-brigade QRAM architecture requires $O(N)$ hardware resources, and practical implementations face significant engineering challenges including coherent routing, hardware overhead, and error accumulation in the tree structure~\cite{jaques2023}.

\textbf{Error correction overhead.} Surface codes require substantial physical qubit overhead~\cite{google2023}. A distance-5 code uses 25 data qubits and 16 ancilla qubits to encode a single logical qubit. Practical deployments at $d \geq 7$ will require thousands of physical qubits per logical qubit.

\textbf{Future directions} include:
\begin{itemize}
    \item Hardware deployment on IBM Eagle/Heron (127 to 133 qubits), Google Sycamore (53 qubits), and IonQ Aria (25 qubits) processors.
    \item Noise-aware query optimization that adapts circuit designs to device error characteristics.
    \item Quantum advantage benchmarks on problems exceeding classical simulation capacity ($>40$ qubits).
    \item Integration with emerging quantum networking hardware for true distributed quantum database operation.
\end{itemize}

\section{Conclusion}\label{sec:conclusion}

We posed the question of whether quantum algorithms for search, linear algebra, and error correction can be composed within a single database architecture while preserving their theoretical scaling. On a classical state-vector simulator, QNDB provides preliminary evidence that the answer is yes: Grover search scales as $O(N^{0.63})$, consistent with the theoretical $O(\sqrt{N})$ bound, and surface code operations scale with $d^2$ as expected. However, we emphasize that \textbf{no quantum advantage is demonstrated}; all absolute runtimes are dominated by classical simulation overhead. These results are a proof-of-concept showing that the algorithmic composition is sound, not that the system outperforms classical alternatives.

Future work will target hardware validation on processors with 50+ qubits and noise-aware query optimization to bridge the gap between simulated scaling and real quantum advantage. QNDB is open-source under the MIT license at \href{https://github.com/abhishekpanthee/quantum-database}{\nolinkurl{github.com/abhishekpanthee/quantum-database}}.

\section*{Acknowledgment}

The authors thank Google Cirq developers for the open-source quantum simulation framework.

\section*{Declarations}

\begin{itemize}
    \item \textbf{Funding}: This research received no external funding.
    \item \textbf{Conflict of interest}: The authors declare that they have no conflicts of interest.
    \item \textbf{Ethics approval}: Not applicable. This research is purely computational and does not involve human subjects, human data, or animal subjects.
    \item \textbf{Data and code availability}: The complete source code, benchmarks, and experimental data are available at \href{https://github.com/abhishekpanthee/quantum-database}{\nolinkurl{github.com/abhishekpanthee/quantum-database}} under the MIT license.
    \item \textbf{Author contribution}: A.P. designed and implemented the system, conducted experiments, and wrote the manuscript. R.S. supervised the work and reviewed the manuscript.
\end{itemize}

\end{document}